\documentclass[runningheads]{llncs}

\usepackage[utf8]{inputenc}
\usepackage[T1]{fontenc}
\usepackage{lmodern}
\usepackage{flafter}
\usepackage{amsmath}
\usepackage{amssymb}
\usepackage{bm}
\usepackage{placeins}
\usepackage{graphicx}
\usepackage{subcaption}
\graphicspath{{Benchmarks/}}
\usepackage{float}
\usepackage{booktabs}
\usepackage{caption}

\usepackage{hyperref}
\usepackage{xcolor}
\definecolor{mygreen}{RGB}{111,155,85}
\definecolor{mypurple}{RGB}{149,117,181}

\usepackage{tikz}
\usepackage{amsmath,graphicx,tikz}
\usetikzlibrary{
  decorations.pathmorphing,
  decorations.markings,
  arrows.meta
}

\hypersetup{
    colorlinks=true,
    linkcolor=blue,
    citecolor=blue,
    urlcolor=blue,
    linktocpage=true
}

\begin{document}

% -------------------------------------------------
% Title
% -------------------------------------------------
\title{Benchmarks for charged Higgs boson searches
    in the Type-I 2HDM+a model
}
\titlerunning{Type-I 2HDM+a benchmarks for charged Higgs bosons}

\author{Sofia Zioga\orcidID{0009-0005-4801-5580}}
\authorrunning{S. Zioga}

\institute{Department of Physics, Aristotle University of Thessaloniki,
54124 Thessaloniki, Greece \\
\email{sofia.zioga@cern.ch}}

\maketitle

% -------------------------------------------------
% Abstract
% -------------------------------------------------
\begin{abstract}
The 2HDM+a model is one of the main models used in the searches
for dark matter at the LHC. Existing benchmarks  have already been
ruled out to a large extent by Run 2 searches. In this talk, we show
that new signatures emerge when we lift the restrictions imposed
by the current benchmarks. We analyse the decay patterns of the
charged Higgs bosons in benchmarks with a Type-I Yukawa sector
and a non-degenerate BSM Higgs sector, demonstrating that they
lead to new experimental signatures, including cascade  decays, that remain unexplored.
\keywords{Charged Higgs bosons \and Type-I 2HDM+\(a\)  \and Dark matter searches at the LHC}
\end{abstract}

% -------------------------------------------------
% Introduction
% -------------------------------------------------
\section{Introduction}

The elementary particles and their interactions as we know them
today are successfully described by the Standard Model (SM) of
particle physics. The discovery of the SM Higgs boson \cite{ATLAS2012Higgs,CMS2012Higgs} completed that
image because it showed how elementary particles gain mass through
their interactions with a universal Higgs field.

Despite its success, the SM does not provide the answer to many
questions that still remain open, including the nature of dark
matter and baryogenesis.

Models with an extended Higgs sector provide a framework in which these open questions can be solved \cite{Ipek:2014gua,Huber:2022ndk}. A widely used model is the 2HDM+a model \cite{Bauer2017Pseudoscalar}
in which two scalar doublets are introduced, in addition to a
pseudoscalar singlet \(a\).

The 2HDM+a model is one of the main models used in the searches for dark matter at the LHC \cite{Abe2020DMWG}. The benchmarks used in Run 2 searches
employed the following restrictions: a Type-II Yukawa sector was
used, the BSM Higgs sector was completely degenerate and the
exact alignment limit was employed. However, these benchmarks have been excluded to a large extent by Run 2 searches \cite{ATLAS2024DMCombination,CMS2021MonoZ} creating the need to lift some of the simplifying assumptions therein.

This was first studied in \cite{Argyropoulos2024TypeI}. 
While still keeping the assumption of the exact alignment limit, that paper proposed benchmarks with a non-degenerate BSM Higgs spectrum using a Type-I Yukawa sector. 
The latter is essential in order to accommodate light BSM Higgs bosons, which are excluded by flavour measurements in Type-II Yukawa sectors \cite{Argyropoulos2024TypeI,Misiak2017Bsgamma}. Considering a non-zero mass splitting between the BSM Higgs bosons also allows to open up new decay modes, however the mass splitting needs to be small enough to respect the constraints from electroweak precision observables \cite{Argyropoulos2024TypeI,Haller2018EWFit}.

In this work we extend the studies performed in \cite{Argyropoulos2024TypeI} to cover the case of charged Higgs bosons.

% -------------------------------------------------
% Basics of the 2HDM+a model
% -------------------------------------------------
\section{Basics of the 2HDM+a model}

The 2HDM+a model extends the scalar sector of the Standard Model
by introducing two Higgs doublets and an additional pseudoscalar
singlet. After electroweak symmetry breaking, the scalar sector
contains charged and neutral Higgs states. The resulting physical
spectrum contains 6 Higgs bosons: the observed 125 GeV
SM Higgs boson, here it is denoted by \(h\), the CP-even
BSM Higgs boson denoted by \(H\), the CP-odd BSM Higgs
here denoted by \(A\), two charged BSM Higgses denoted by
\(H^\pm\) and the pseudoscalar mediator \(a\) together with
a fermionic dark matter particle \(\chi\) (which is a SM singlet).

This model introduces 12 new parameters in total: the masses of the Higgs bosons and the DM candidate \(m_H\), \(m_A\), \(m_a\), \(m_{H^\pm}\) and \(m_{\chi}\), the ratio of the Vacuum Expectation Values of the two doublets \(\tan\beta\), the mixing between the two CP-odd BSM Higgs bosons \(A\) and \(a\), \(\sin\theta\), the dark sector Yukawa coupling \(y_\chi\), the triple and quartic BSM Higgs couplings \(\lambda_{3}\), \(\lambda_{P1}\) and
\(\lambda_{P2}\), the deviation from the alignment limit \(\cos(\beta-\alpha)\).

In the following we allow \(m_H\), \(m_A\), \(m_{H^\pm}\),\(\tan\beta\) and \(\sin\theta\) to vary. The DM mediator mass is set to $m_a=100$ GeV and the DM candidate mass is set to $m_\chi=10$ GeV. The rest of the parameters are fixed to the values proposed in \cite{Argyropoulos2024TypeI}.

% -------------------------------------------------
% Charged Higgs boson decays in Type-I 2HDM+a
% -------------------------------------------------
\section{Charged Higgs boson decays in Type-I 2HDM+a}

The \(H^\pm\) Higgs bosons can either be produced directly via \(gg \rightarrow tbH^\pm\) or indirectly via the decays of the \(A\) or \(H\) BSM Higgs bosons (\(A \rightarrow H^\pm W^\mp\), \(H \rightarrow H^\pm W^\mp\), \(H \rightarrow H^\pm H^\mp\)). In the direct production,
\(H^\pm\) is produced in association with a top and a bottom quark, with \(H^\pm\) further decaying into the available open channels (\(H^\pm \rightarrow cs/tb/HW^\pm/AW^\pm/aW^\pm\)).

A non-degenerate BSM Higgs sector can lead to cascade decays that produce complicated signatures for which no dedicated searches exist. A representative set is shown in  
Figure~\ref{fig:charged-higgs-signatures}.

% -------------------------------------------------
% Feynman diagrams: production and decay signatures
% -------------------------------------------------

\begingroup

\tikzset{
  ch fermion/.style={
    line width=0.45pt,
    postaction={decorate},
    decoration={
      markings,
      mark=at position 0.55 with {
        \arrow{Stealth[length=1.2mm,width=0.9mm]}
      }
    }
  },
  ch scalar/.style={
    line width=0.45pt,
    dashed
  },
  ch vector/.style={
    line width=0.45pt,
    decorate,
    decoration={
      snake,
      amplitude=0.8pt,
      segment length=3pt,
      pre length=1pt,
      post length=1pt
    }
  },
  ch gluon/.style={
    line width=0.45pt,
    decorate,
    decoration={
      coil,
      amplitude=1pt,
      segment length=3pt,
      aspect=0.7
    }
  },
  ch diagram/.style={
    x=0.55cm,
    y=0.55cm,
    font=\scriptsize,
    every node/.style={inner sep=1pt}
  }
}

% Common bounding box for aligned panels.
\newcommand{\chBounds}{%
  \path[use as bounding box]
    (-0.5,-3) rectangle (6,2);
}

% Fermion pair with daughter directions at +/-30 degrees
% relative to the parent's direction.
%
% Arguments:
% #1 decay vertex
% #2 parent direction in degrees
% #3 fermion label
% #4 antifermion label
\newcommand{\chPair}[4]{%
  \path (#1) ++({#2+30}:1.05) coordinate (f1);
  \path (#1) ++({#2-30}:1.05) coordinate (f2);

  \draw[ch fermion]
    (#1) -- (f1) node[right] {$#3$};
  \draw[ch fermion]
    (f2) node[right] {$#4$} -- (#1);
}

% gg -> A through an unlabelled fermion loop,
% followed by A -> W- H+.
\newcommand{\chResonant}{%
  \coordinate (lu) at (0.7,0.45);
  \coordinate (ld) at (0.7,-0.45);
  \coordinate (lr) at (1.5,0);
  \coordinate (av) at (2.45,0);

  \path (av) ++(-30:1.05) coordinate (hp);
  \path (av) ++(30:1.05) coordinate (wm);

  \draw[ch gluon]
    (0,1.05) node[left] {$g$} -- (lu);
  \draw[ch gluon]
    (0,-1.05) node[left] {$g$} -- (ld);

  \draw[ch fermion] (lu) -- (lr);
  \draw[ch fermion] (lr) -- (ld);
  \draw[ch fermion] (ld) -- (lu);

  \draw[ch scalar]
    (lr) -- node[above] {$A$} (av);
  \draw[ch vector]
    (av) -- (wm) node[right] {$W^-$};
  \draw[ch scalar]
    (av) -- node[below left] {$H^+$} (hp);
}

% H+ -> W+ phi, followed by phi -> f fbar.
% The incoming H+ direction is -30 degrees.
\newcommand{\chCascade}[3]{%
  \path (hp) ++(0:1.05) coordinate (wp);
  \path (hp) ++(-60:1.05) coordinate (dv);

  \draw[ch vector]
    (hp) -- (wp) node[right] {$W^+$};
  \draw[ch scalar]
    (hp) -- node[left] {$#1$} (dv);

  \chPair{dv}{-60}{#2}{#3}
}

% Representative topology for gg -> t bbar H-,
% followed by H- -> W- H.
\newcommand{\chAssociated}{%
  \coordinate (vu) at (1.2,1);
  \coordinate (vy) at (1.2,0);
  \coordinate (vd) at (1.2,-1);
  \coordinate (hp) at (2.4,0);

  \path (hp) ++(30:1.05) coordinate (wm);
  \path (hp) ++(-30:1.05) coordinate (hv);

  \draw[ch gluon]
    (0,1.55) node[left] {$g$} -- (vu);
  \draw[ch gluon]
    (0,-1.55) node[left] {$g$} -- (vd);

  \draw[ch fermion]
    (vu) -- (2,1.55) node[right] {$t$};
  \draw[ch fermion]
    (2,-1.55) node[right] {$\bar b$} -- (vd);
  \draw[ch fermion]
    (vd) -- node[left] {$b$} (vy);
  \draw[ch fermion]
    (vy) -- node[left] {$t$} (vu);

  \draw[ch scalar]
    (vy) -- node[above] {$H^-$} (hp);
  \draw[ch vector]
    (hp) -- (wm) node[right] {$W^-$};
  \draw[ch scalar]
    (hp) -- node[below left] {$H$} (hv);
}

% NEW macro — ONLY for diagram (e)
\newcommand{\chAssociatedA}{%
  \coordinate (vu) at (1.2,1);
  \coordinate (vy) at (1.2,0);
  \coordinate (vd) at (1.2,-1);
  \coordinate (hp) at (2.4,0);

  \path (hp) ++(30:1.05) coordinate (wm);
  \path (hp) ++(-30:1.05) coordinate (hv);

  \draw[ch gluon]
    (0,1.55) node[left] {$g$} -- (vu);
  \draw[ch gluon]
    (0,-1.55) node[left] {$g$} -- (vd);

  \draw[ch fermion]
    (vu) -- (2,1.55) node[right] {$\bar t$};
  \draw[ch fermion]
    (2,-1.55) node[right] {$b$} -- (vd);
  \draw[ch fermion]
    (vd) -- node[left] {$b$} (vy);
  \draw[ch fermion]
    (vy) -- node[left] {$t$} (vu);

  \draw[ch scalar]
    (vy) -- node[above] {$H^+$} (hp);
  \draw[ch vector]
    (hp) -- (wm) node[right] {$W^+$};
  \draw[ch scalar]
    (hp) -- node[below left] {$a$} (hv);
}

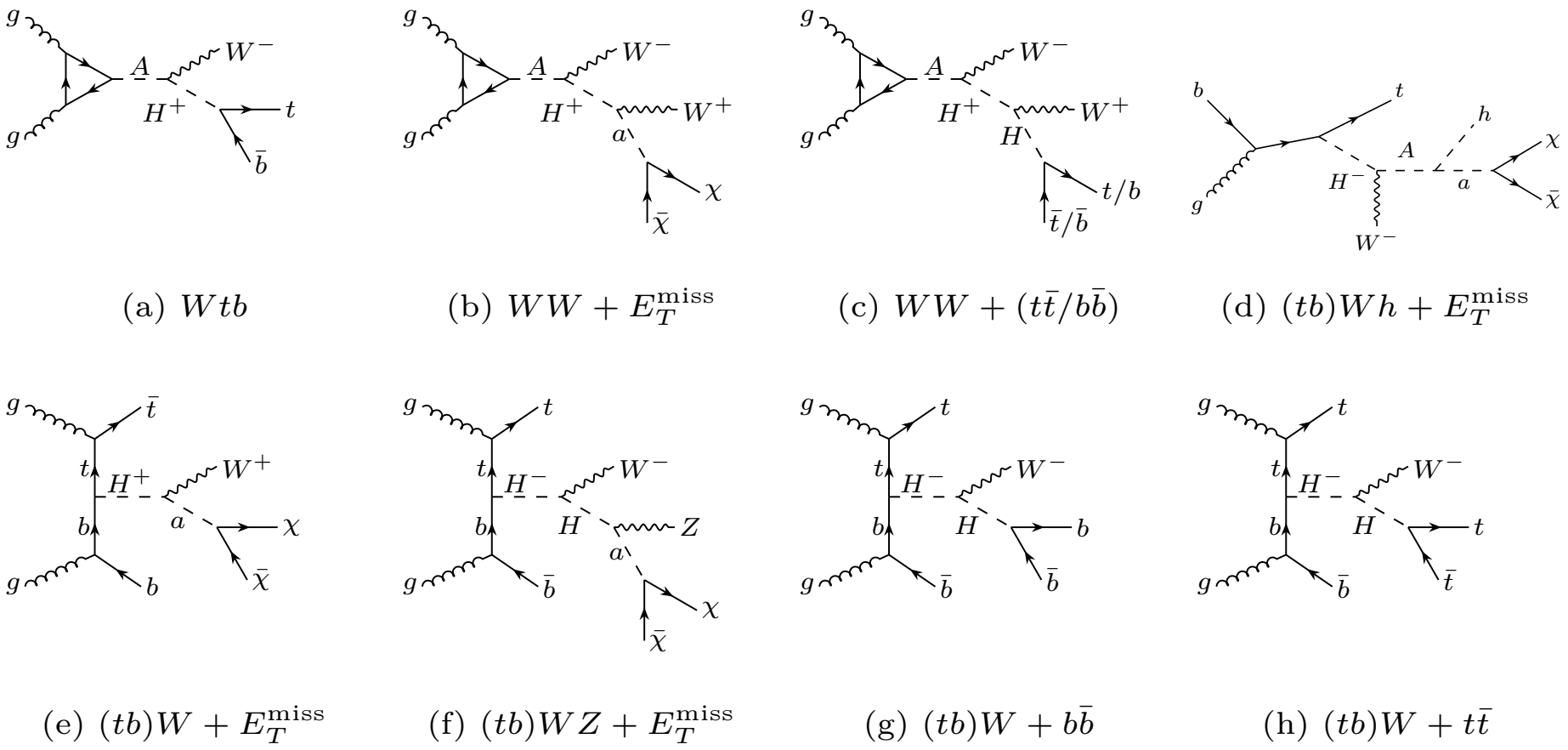
\begin{figure}[htbp]
\centering

% =================================================
% First row
% =================================================

% (a) gg -> A -> W- H+, H+ -> t bbar
\begin{minipage}[t]{0.24\textwidth}
\centering
\resizebox{\linewidth}{!}{%
\begin{tikzpicture}[ch diagram]
  \chBounds
  \chResonant
  \chPair{hp}{-30}{t}{\bar b}
\end{tikzpicture}}
\par\smallskip
{\scriptsize (a) \(Wtb\)}
\end{minipage}\hfill
%
% (b) H+ -> W+ a, a -> chi chibar
\begin{minipage}[t]{0.24\textwidth}
\centering
\resizebox{\linewidth}{!}{%
\begin{tikzpicture}[ch diagram]
  \chBounds
  \chResonant
  \chCascade{a}{\chi}{\bar\chi}
\end{tikzpicture}}
\par\smallskip
{\scriptsize (b) \(WW+E_T^{\mathrm{miss}}\)}
\end{minipage}\hfill
%
% (c) H+ -> W+ H, H -> t/tbar and b/bbar
\begin{minipage}[t]{0.24\textwidth}
\centering
\resizebox{\linewidth}{!}{%
\begin{tikzpicture}[ch diagram]
  \chBounds
  \chResonant
  \chCascade{H}{t/b}{\bar t /\bar b}
\end{tikzpicture}}
\par\smallskip
{\scriptsize (c)  \(WW+(t\bar t/b\bar b)\)}
\end{minipage}\hfill
%
% (d) gb -> t H-, H- -> W- A, A -> h a, a -> chi chibar
\begin{minipage}[t]{0.24\textwidth}
\centering
\resizebox{\linewidth}{!}{%
\begin{tikzpicture}[ch diagram]

  % Vertices
  \coordinate (v1) at (0,0);
  \coordinate (v2) at (1.3,0.25);
  \coordinate (v3) at (2.5,-0.45);
  \coordinate (v4) at (3.7,-0.45);
  \coordinate (v5) at (4.9,-0.45);

  % Incoming b quark
  \draw[ch fermion] (-1,1) -- (v1);
  \node[above left] at (-1,1) {$b$};

  % Incoming gluon
  \draw[ch gluon] (-1,-1) -- (v1);
  \node[below left] at (-1,-1) {$g$};

  % Internal fermion line
  \draw[ch fermion] (v1) -- (v2);

  % Outgoing top quark
  \draw[ch fermion] (v2) -- (2.8,1.0);
  \node[above right] at (2.8,1.0) {$t$};

  % Charged Higgs H-
  \draw[ch scalar] (v2) -- (v3);
  \node[below] at (1.9,-0.35) {$H^-$};

  % H- -> W- A
  \draw[ch vector] (v3) -- (2.5,-1.6);
  \node[below] at (2.5,-1.6) {$W^-$};

  \draw[ch scalar] (v3) -- (v4);
  \node[above] at (3.1,-0.25) {$A$};

  % A -> h a
  \draw[ch scalar] (v4) -- (4.5,0.5);
  \node[above right] at (4.5,0.5) {$h$};

  \draw[ch scalar] (v4) -- (v5);
  \node[below] at (4.3,-0.55) {$a$};

  % a -> chi chibar
  \draw[ch fermion] (v5) -- (5.9,0.15);
  \node[right] at (5.9,0.15) {$\chi$};

  \draw[ch fermion] (v5) -- (5.9,-1.05);
  \node[right] at (5.9,-1.05) {$\bar{\chi}$};

\end{tikzpicture}}
\par\smallskip
{\scriptsize (d) \((tb)Wh+E_T^{\mathrm{miss}}\)}
\end{minipage}

\par\vspace{0.4cm}

% =================================================
% Second row
% =================================================

% (e) gg -> tbar b H+, H+ -> W+ a, a -> chi chibar
\begin{minipage}[t]{0.24\textwidth}
\centering
\resizebox{\linewidth}{!}{%
\begin{tikzpicture}[ch diagram]
  \chBounds
  \chAssociatedA
  \chPair{hv}{-30}{\chi}{\bar\chi}
\end{tikzpicture}}
\par\smallskip
{\scriptsize (e) \((tb)W+E_T^{\mathrm{miss}}\)}
\end{minipage}\hfill
%
% (f) H -> Za, a -> chi chibar
\begin{minipage}[t]{0.24\textwidth}
\centering
\resizebox{\linewidth}{!}{%
\begin{tikzpicture}[ch diagram]
  \chBounds
  \chAssociated

  \path (hv) ++(0:1.05) coordinate (z);
  \path (hv) ++(-60:1.05) coordinate (dv);

  \draw[ch vector]
    (hv) -- (z) node[right] {$Z$};
  \draw[ch scalar]
    (hv) -- node[left] {$a$} (dv);

  \chPair{dv}{-60}{\chi}{\bar\chi}
\end{tikzpicture}}
\par\smallskip
{\scriptsize (f) \((tb)WZ+E_T^{\mathrm{miss}}\)}
\end{minipage}\hfill
%
% (g) H -> b bbar
\begin{minipage}[t]{0.24\textwidth}
\centering
\resizebox{\linewidth}{!}{%
\begin{tikzpicture}[ch diagram]
  \chBounds
  \chAssociated
  \chPair{hv}{-30}{b}{\bar b}
\end{tikzpicture}}
\par\smallskip
{\scriptsize (g) \((tb)W+b\bar b\)}
\end{minipage}\hfill
%
% (h) H -> t tbar
\begin{minipage}[t]{0.24\textwidth}
\centering
\resizebox{\linewidth}{!}{%
\begin{tikzpicture}[ch diagram]
  \chBounds
  \chAssociated
  \chPair{hv}{-30}{t}{\bar t}
\end{tikzpicture}}
\par\smallskip
{\scriptsize (h) \((tb)W+t\bar t\)}
\end{minipage}

\caption{Representative production and decay diagrams for the
eight selected channels. Charge-conjugate processes are implied.}
\label{fig:charged-higgs-signatures}
\end{figure}

\endgroup

% -------------------------------------------------
% Benchmarks
% -------------------------------------------------
\section{Benchmarks}

For each of the \(H^\pm\) decays mentioned above, we try to identify whether we can construct benchmarks, which are compatible with the existing experimental constraints, and where each of the aforementioned decays becomes dominant. 
We vary the value of
the mass splitting of the \(A\) and \(H^\pm\) bosons
$m_A$ - $m_{H^\pm}$, \(\tan\beta\) and \(\sin\theta\)
for all benchmarks, while the value of the mass of the dark
matter mediator \(m_a\) remains constant.

In the construction of these benchmarks the following restrictions are considered.  We only consider low \(\sin\theta\) values because the high \(\sin\theta\) region is already very constrained \cite{ATLAS2024DMCombination}. Generally, the $\rho$ constraints impose that one out of the two possible mass splittings between $m_A,m_H,m_{H^{\pm}}$ be small. Therefore for most of the considered benchmarks, we take $m_A=m_{H^{\pm}}$ or $m_H=m_{H^{\pm}}$. However we also consider  benchmarks with two mass splittings, since the parameter space which is still compatible with the $\rho$ constraints gives rise to novel signatures (e.g. Figure~\ref{fig:charged-higgs-signatures}). 
%The Feynman diagram (a) requires an additional constraint, it needs to employ 2 mass splittings instead of one, and they both have to be small and close to each other. The final state (d) displayed in Figure~\ref{fig:charged-higgs-signatures} was designed to make \(H^\pm \rightarrow H^\pm H^\mp\) dominant.
The determination of the parameter space that is compatible with the $\rho$ constraints follows~\cite{Argyropoulos2024TypeI}.
We take \(\tan\beta\geq3\), in order to evade the constraints from flavour measurements, thus allowing the possibility to have BSM Higgs bosons lighter than 125 GeV.
However, \(\tan\beta\) cannot be too large, because the cross-sections are proportional to $\frac{1}{\tan^2\beta}$.
The benchmarks considered are shown in Table~\ref{tab:benchmarks}. 

\begin{table}[tbp]
    \centering
    \caption{Benchmark points considered in this work.}
    \label{tab:benchmarks}
    \begin{tabular*}{0.6\linewidth}{@{\extracolsep{\fill}}cccc@{}}
        \toprule
        Benchmark & $m_A-m_{H^\pm}$ [GeV] & $\tan\beta$ & $\sin\theta$ \\
        \midrule
        B0 & 0 & 10 & 0 \\
        B2 & 0 & 3 & 0.05 \\
        B3 & 0 & 10 & 0.2 \\
        B4 & 0 & 3 & 0.2 \\
        B5 & 100 & 10 & 0.05 \\
        B21 & -90 & 30 & 0.05 \\
        B101 & 180 & 5 & 0.2 \\
        \bottomrule
    \end{tabular*}
\end{table}

The benchmarks B0, B2, B3 and B4 have only one mass splitting. The B0 benchmark corresponds to the 2HDM model without the $a$ boson, since for $\sin\theta=0$ the $a$ boson decouples. 
%Signatures with the final states of \( b\bar{b} + W\bar{W}\) and \( t\bar{t} + W\bar{W}\) arise only in fine tuned benchmarks that are severely constrained. The B21 benchmark was designed to probe final states with  $m_A < m_{H^\pm}$, like the one shown in Feynman diagram (d). On the contrary, the B101 benchmark was mainly invented to represent the signatures that appear for $m_A > m_{H^\pm}$, one of which is shown in feynman diagram (b). Both of these two Feynman diagrams represent the indirect production of \(H^\pm\) through \(A\).

% -------------------------------------------------
% Results
% -------------------------------------------------
\section{Results}
From the Feynman diagrams in Figure~\ref{fig:charged-higgs-signatures}, it is evident that there are several final states that have not yet been explored with dedicated searches at the LHC. 

\begin{figure}[hp]
    \centering
    \captionsetup[subfigure]{font=small,skip=2pt}

    \begin{subfigure}{0.48\textwidth}
        \centering
        \includegraphics[width=0.7\linewidth]{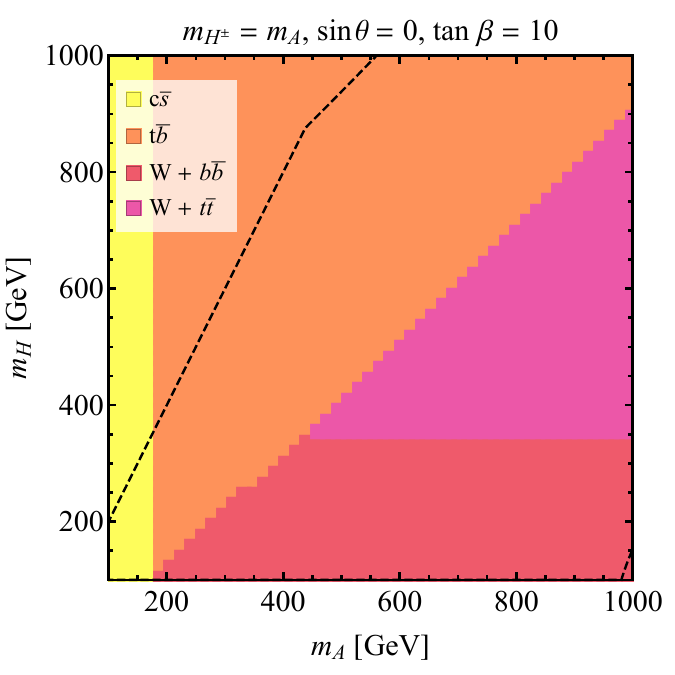}
        \caption{\(H^\pm\) decays: B0}
        \label{fig:benchmark-B0}
    \end{subfigure}
    \hfill
    \begin{subfigure}{0.48\textwidth}
        \centering
        \includegraphics[width=0.7\linewidth]{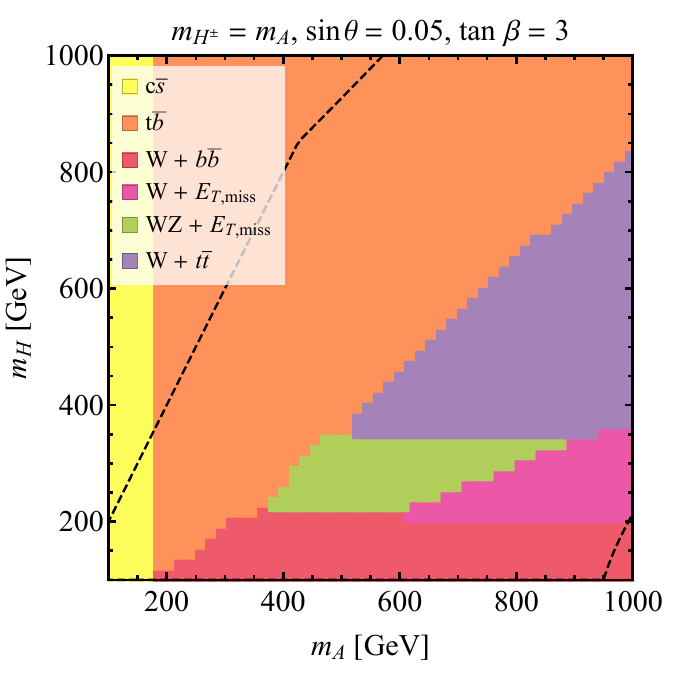}
        \caption{\(H^\pm\) decays: B2}
        \label{fig:benchmark-B2}
    \end{subfigure}

    \par\medskip

    \begin{subfigure}{0.48\textwidth}
        \centering
        \includegraphics[width=0.7\linewidth]{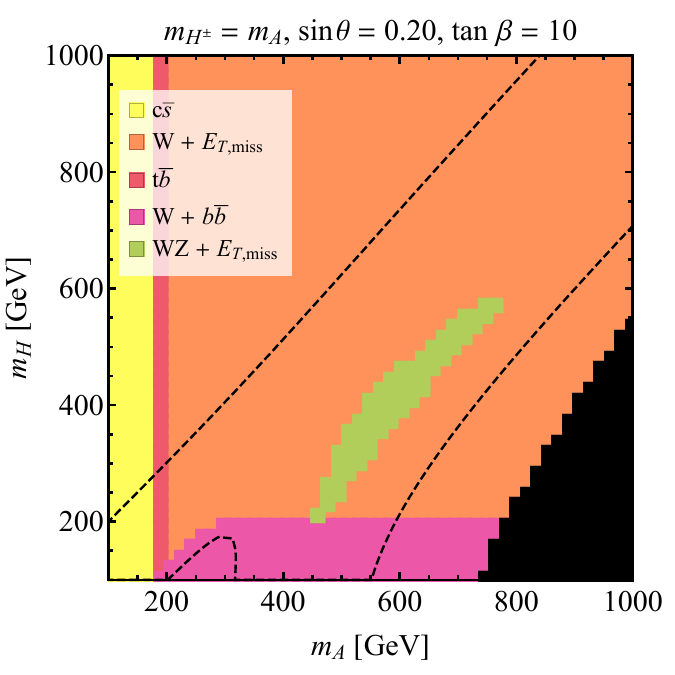}
        \caption{\(H^\pm\) decays: B3}
        \label{fig:benchmark-B3}
    \end{subfigure}
    \hfill
    \begin{subfigure}{0.48\textwidth}
        \centering
        \includegraphics[width=0.7\linewidth]{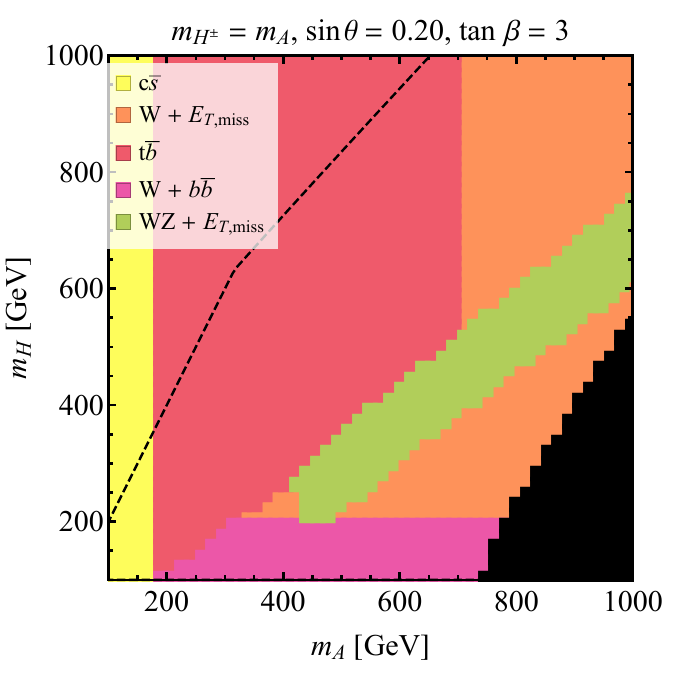}
        \caption{\(H^\pm\) decays: B4}
        \label{fig:benchmark-B4}
    \end{subfigure}

    \par\medskip

    \begin{subfigure}{0.48\textwidth}
        \centering
        \includegraphics[width=0.7\linewidth]{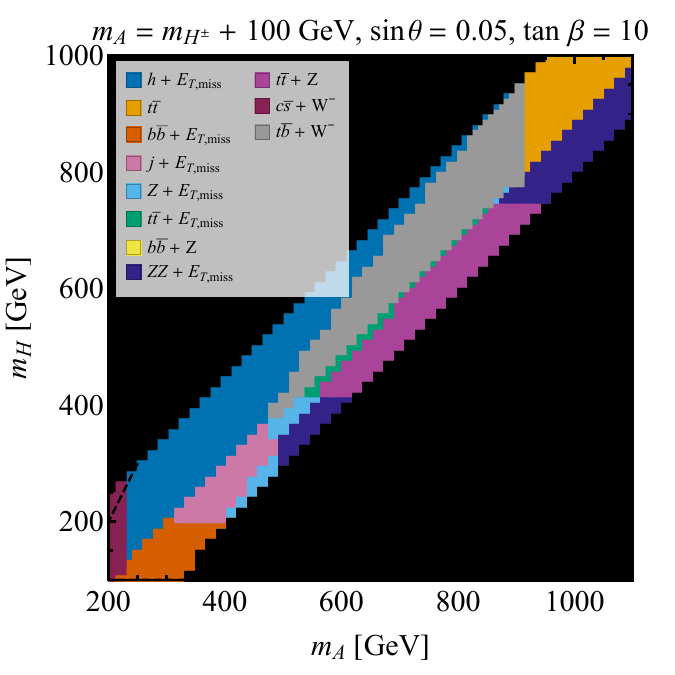}
        \caption{\(A\) decays: B5}
        \label{fig:benchmark-B5}
    \end{subfigure}
    \hfill
    \begin{subfigure}{0.48\textwidth}
        \centering
        \includegraphics[width=0.7\linewidth]{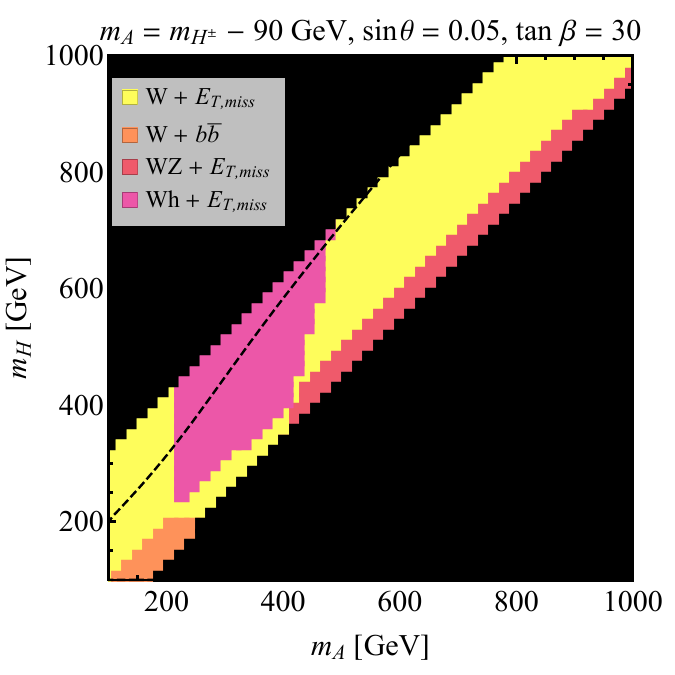}
        \caption{\(H^\pm\) decays: B21}
        \label{fig:benchmark-B21}
    \end{subfigure}
    \hfill
    \begin{subfigure}{0.48\textwidth}
        \centering
        \includegraphics[width=0.7\linewidth]{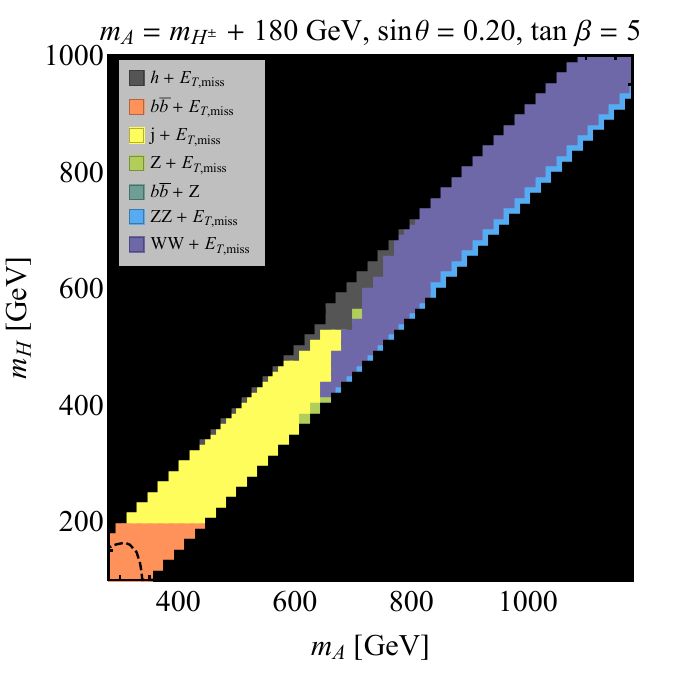}
        \caption{\(A\) decays: B101}
        \label{fig:benchmark-B101}
    \end{subfigure}

    \caption{Dominant decay chains shown in different colours for the benchmarks points considered in Table~\ref{tab:benchmarks}. In the region outside the dashed black line the widths of the BSM Higgs bosons become large ($\Gamma/M > 30\%$). The blacked region indicates the parameter space, which is incompatible with the $\rho$ constraints.}
    \label{fig:benchmarks}
\end{figure}

In order to locate the parameter space where each of these signatures dominates, we determine the maximum $\text{BR}(\Phi\to Y)$, with $\Phi=A,H,H^{\pm}$ for each $(m_A,m_H)$ point in each benchmark, where $Y$ contains all the decay channels that are open. When $Y$ contains a cascade decay (e.g. $H^{\pm}\to H{W^\pm}$,$H\to Za$) we use the product of all BSM Higgs decays. The decay chains that have the maximum BR are shown in the coloured regions in  Figure~\ref{fig:benchmarks} for each benchmark point.

%For the indirect production of \(H^\pm\) (via the decay of an $A$ or $H$ boson), new signatures 
%the signatures that arise in the benchmarks we consider are generally the same as those in [1], with the exception of . However, for the direct production of the charged Higgs bosons, several new signatures appear, and some of them still remain unexplored. In the first line of Figure~\ref{fig:charged-higgs-signatures} all of the unexplored and novel signatures of the indirect production of \(H^\pm\) through A are displayed. Graphs that show interesting final states of the direct production of \(H^\pm\) can be seen in the second line.

\begin{itemize}
    \item[\textcolor{orange}{$\blacksquare$}] $Wt b$ : this final state corresponds to diagram (a) in Figure~\ref{fig:charged-higgs-signatures} and is dominant in several benchmark scenarios. While this signature also appears in SM $t\bar{t}$ production and resonant $A/H\to t\bar{t}$, the final-state topology is different and no dedicated searches for this process exist so far.\\[-6pt]

    \item[\textcolor{blue}{$\blacksquare$}] $WW+E_T^{\mathrm{miss}}$ : corresponding to diagram (b); this signature arises only in a small number of  fine-tuned benchmark scenarios. The same final state also arises in chargino pair production and in models with two DM mediators~\cite{Duerr:2016tmh} albeit with a different topology. It remains to be seen whether existing searches~\cite{ATLAS2020Charginos,ATLAS2021DarkHiggsVV} can constrain this parameter space.\\[-6pt]
    
    \item[\textcolor{cyan}{$\blacksquare$}] $WW+t\bar t\,/b\bar b$ : these two final states represented by diagram (c), namely $W^+W^-+t\bar t$ and $W^+W^-+b\bar b$. remain largely unexplored. These appear only in a limited number of fine-tuned benchmarks in a parameter space which is incompatible with the $\rho$ constraints.\\[-6pt]
    
    \item[\textcolor{magenta}{$\blacksquare$}] $(tb) Wh+E_T^{\mathrm{miss}}$ : this signature, depicted in diagram (d), is dominant in a large region of B21 and remains unexplored.\\[-6pt]
    
    \item[\textcolor{pink}{$\blacksquare$}] (tb)$W+ E_T^{\mathrm{miss}}$ : As illustrated in diagram (e), this signature is dominant in most benchmark scenarios, with the exception of those for which $\sin\theta=0$. This signature can be constrained from the ATLAS \(tW+E_T^{\mathrm{miss}}\) DM search~\cite{ATLAS2023tWDM}, which targets the same production and decay mechanism. It is worth noting that aforementioned search used a Type-II 2HDM+a interpretation, where this signature dominates at high $\sin\theta$, and high $\tan\beta$ values. In Type-I, increasing $\tan\beta$ suppresses the $H^\pm\to tb$ decay, allowing $H^\pm\to aW^\pm$ to become the leading decay even at smaller $\sin\theta$.\\[-6pt]
    
    \item[\textcolor{mygreen}{$\blacksquare$}]  $(tb)WZ+E_T^{\mathrm{miss}}$ : the signature corresponding to diagram (f) is dominant in several benchmark scenarios and may be subject to constraints from existing $t\bar{t}Z$ measurements~\cite{ATLAS2024ttZ,CMS2020ttZ} or searches for stop production in final states containing a $Z$ boson~\cite{ATLAS2020StopHZ}.\\[-6pt]
    
    \item[\textcolor{red}{$\blacksquare$}] $(tb)W+b\bar b$ : this final state, represented by diagram (g), arises in several benchmark scenarios. This final state is the same as the one arising from $gg\to tbH^{\pm},H^{\pm}\to tb$, which has been probed in~\cite{ATLAS2021ChargedTb,CMS2020ChargedTb}, although with a different topology.\\[-6pt]

      \item[\textcolor{mypurple}{$\blacksquare$}]  $(tb)W+t\bar t$ : as illustrated in diagram (h), this signature is relevant in a limited number of benchmark scenarios. This could potentially be constrained by searches for 4-top resonant production~\cite{ATLAS2023ResonantFourTop,CMS2026ResonantFourTop}, although the latter feature a different topology.

\end{itemize}

% Add to your document:

% -------------------------------------------------
% Conclusions
% -------------------------------------------------
\section{Conclusions}

In this work, we have investigated the phenomenology of the charged Higgs boson production in the Type-I 2HDM+a model with a non-degenerate BSM Higgs sector. 

After inspecting all the possible production and decay modes of the charged Higgs bosons, we constructed specific benchmarks in which the resulting final states become dominant.

Our analysis demonstrates that several new signatures appear, for which no dedicated searches have been performed. While similar signatures appear in previously explored models, the final-state topology is generally different, therefore it remains to be explored, whether the existing searches can constrain these benchmarks or whether new dedicated searches are necessary.

% -------------------------------------------------
% Acknowledgements
% -------------------------------------------------
\begin{credits}
\subsubsection{\ackname} The author would like to thank the organisers of HEP2026 for the opportunity to present this work. The author thanks Uli Haisch for providing the Mathematica notebook used in \cite{Argyropoulos2024TypeI}, on the basis of which the benchmarks were developed, as well as Spyros Argyropoulos for supervising the project and providing comments on the manuscript.

\subsubsection{\discintname}
The author has no competing interests.
\end{credits}

\FloatBarrier

% -------------------------------------------------
% Bibliography
% -------------------------------------------------
%\addcontentsline{toc}{section}{References}
\bibliographystyle{splncs04}
\bibliography{bibliography}

\end{document}